\documentclass{moriond}

\def\be{\begin{equation}}
\def\ee{\end{equation}}
\def\bea{\begin{eqnarray}}
\def\eea{\end{eqnarray}}

\newcommand{\Photo}{}

\usepackage{xspace}

\newcommand{\hubble}{\ensuremath{H_0}\xspace}
\newcommand{\coupling}{\ensuremath{g_{a\gamma}}\xspace}
\newcommand{\mass}{\ensuremath{m_a}\xspace}
\newcommand{\diff}{\mathrm{d}}
\newcommand{\nuInu}{\ensuremath{\nu I_\nu}}

\newcommand{\fdiff}{\ensuremath{f_\mathrm{diff}}}

\begin{document}
\vspace*{4cm}
\title{ Cosmological parameters measurements with very-high energy gamma rays }

\author{ L. Gréaux }

\address{ Fakultät für Physik \& Astronomie, Ruhr-Universität Bochum, \\
D-44780 Bochum, Germany }

\maketitle\abstracts{The extragalactic background light (EBL), the sum of all emissions from astrophysical objects since the cosmic dark ages, can act as a target photon field for very-high energy (VHE; $E > 100$\,GeV) $\gamma$-rays. In this talk, we present the possible measurements enabled by this interaction, spanning both particle physics and cosmology. In particular, based on the results from the past decades of $\gamma$-ray astronomy, we present constraints on the decay rate of hypothetical axion-like particles, as well as the current and potential future $\gamma$-ray cosmology measurements of the local expansion rate of the Universe, the Hubble constant \hubble.}

\section{Introduction}

The sum of all photon emissions following the cosmic dark ages form the extragalactic background light (EBL).\cite{Driver:2021arXiv210212089D}
The EBL is dominated by the light produced by resolved galaxies, the integrated galactic light (IGL),\cite{Driver:2016ApJ...827..108D,Koushan:2021MNRAS.503.2033K} contributing to both the cosmic optical background (COB; 0.1~--~8\,$\mu$m) and to the cosmic infrared background (CIB; 8~--~1000\,$\mu$m).
The IGL can be measured by counting galaxies observed with deep field surveys, and is currently known with precision $5-20$\,\%.
However, the intensity of the IGL only represents a lower bound on the total EBL intensity, as diffuse sources also contribute to its brightness.
$\gamma$-rays at very-high energy (VHE; $E > 100$\,GeV) provide an alternative, comprehensive pathway to constrain the EBL, which can act as a target photon field for $\gamma$-rays to produce $\mathrm{e^-}/\mathrm{e^+}$ pairs. This interaction, resulting in an absorption imprint in the spectra of extragalactic sources, is characterized by its optical depth $\tau$. For $\gamma$-rays emitted at redshift $z$ observed with energy $E$, it reads
\begin{equation} \label{eq:tau}
    \tau{(E, z)} =
    \int^{z}_0 \diff z' \frac{\partial L}{\partial z'}(z')
    \int^{\infty}_0 \diff \epsilon' \frac{4\pi}{c}\frac{\nuInu(\epsilon', z')}{\epsilon'^2}
    \int_{-1}^1 \diff \mu' \frac{1- \mu'}{2} \sigma_{\gamma \gamma}\left( E(1+z'), \epsilon',\mu'\right) {\rm ,}
\end{equation}
where $\nuInu$ is the EBL specific intensity, and $\sigma_{\gamma\gamma}$ corresponds to the Breit–Wheeler cross section. The comoving distance element in a flat $\Lambda$CDM cosmology is given by
\begin{equation} \label{eq:distance_element}
    \frac{\partial L}{\partial z} =\frac{c}{\hubble} \frac{1}{1+z} \frac{1}{\sqrt{\Omega_\Lambda + \Omega_m (1+z)^3}} {\rm .}
\end{equation}

Observations from the current generation of ground-based $\gamma$-ray instruments have allowed the precise measurement of the EBL intensity, which has been found to be compatible with the IGL.\cite{Greaux:2024ApJ...975L..18G}
Through this agreement, it is possible to constrain the contribution of potential diffuse sources.
In Section~\ref{sec:alp}, we present constraints on the decay rate of hypothetical heavy axion-like particles (ALP), based on their potential contribution to the EBL.

Fundamental physics and cosmology can further be studied within observationnal $\gamma$-ray cosmology.
The emissions associated with the $\mathrm{e^-}/\mathrm{e^+}$ pairs produced by VHE $\gamma$-rays can be used to place constraints on the intergalactic magnetic fields.\cite{Keita_Moriond}
Potential oscillations between $\gamma$-rays and light ALP, which can propagate unimpeded by the EBL, could lead to an effective diminution of the optical depth.\cite{Grimaud_Moriond}
The pair-creation cross-section would also be sensitive to possible Lorentz invariance violation effects, complementing searches of spectral and temporal dispersions in $\gamma$-ray observations.\cite{Plard_Moriond}
In Section~\ref{sec:hubble}, we present the measurements of the Hubble constant enabled by $\gamma$-ray cosmology already obtained with the current generation of instruments, as well as the possible precision achievable with the upcoming Cherenkov Telescope Array Observatory (CTAO).

We adopt as a baseline a concordance $\Lambda$CDM model with $\Omega_m = 0.3$, $\Omega_\Lambda = 0.7$, and $\hubble = 70$\,km\,s$^{-1}$\,Mpc$^{-1}$, except in the last section where \hubble is left as a free parameter. The results presented have been adapted from \cite{Greaux:20252h}.

\section{Constraints on the decay rate of axion-like particles}
\label{sec:alp}

\begin{figure}[t!]
    \centering
    \includegraphics[width=\linewidth]{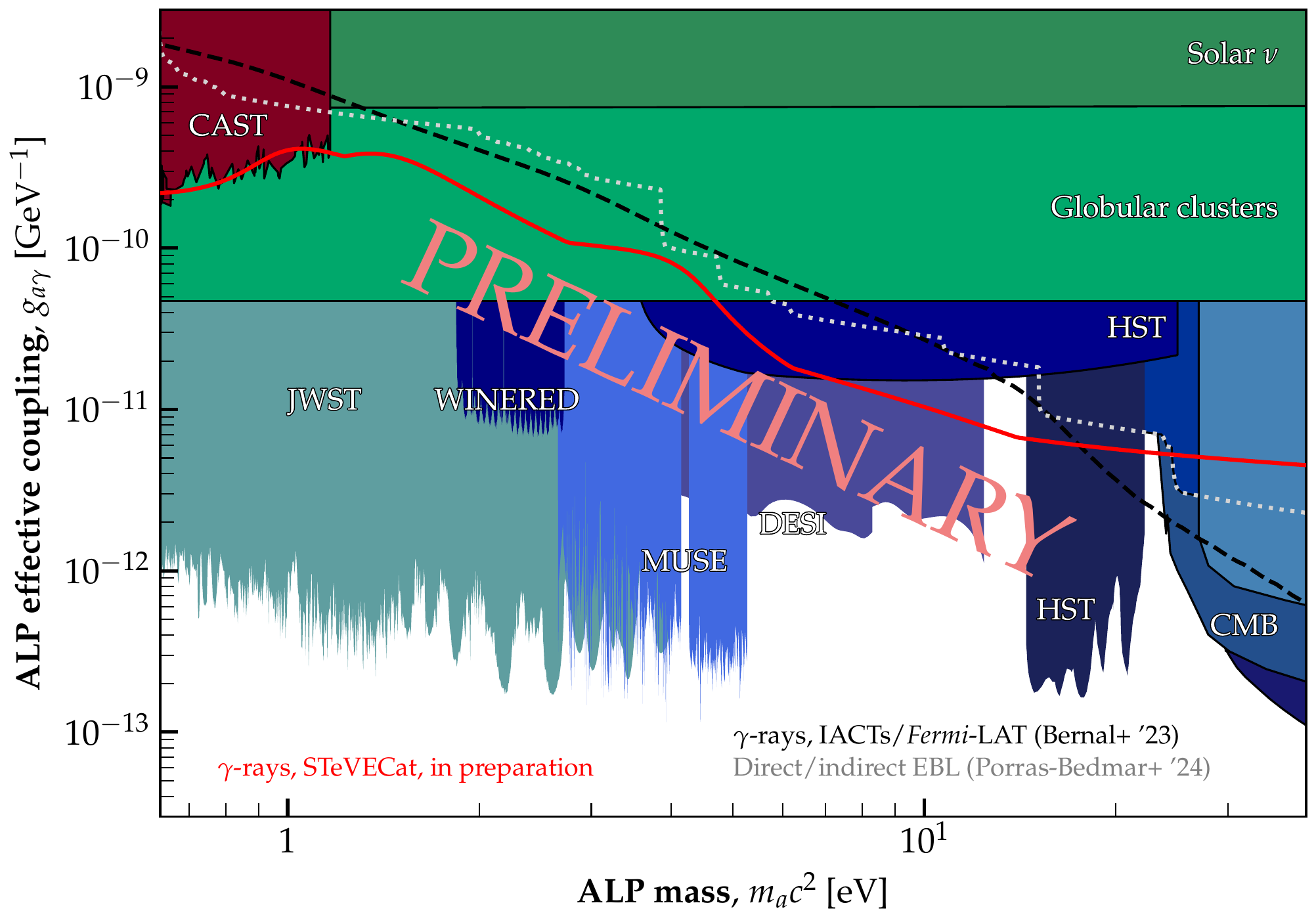}
    \caption[]{
       Effective axion–photon coupling, \coupling, as a function of ALP mass, \mass.
       The red solid line indicates the upper limits derived from $\gamma$-ray measurements.\cite{Greaux:2024ApJ...975L..18G,Greaux:20252h}
       For comparison, the black dashed line shows constraints derived from combined VHE and HE $\gamma$-ray observations,\cite{Bernal:2023PhRvD.107j3046B}
       and the dotted gray line reflects limits based on direct and indirect EBL measurements.\cite{Porras-Bedmar:2024PhRvD.110j3501P}
       Parameter space above each curve is excluded.
       The shaded regions represent exclusion bounds from other searches.\cite{OHare:2020_3932430}
       Adapted from \cite{Greaux:20252h}.
    }
    \label{fig:alp_constraints}
\end{figure}

Potential EBL components beyond the IGL can be probed using the agreement between the EBL derived from $\gamma$-ray observations and from galaxy counts.\cite{Greaux:2024ApJ...975L..18G,Greaux:20252h}
ALPs are dark matter candidates, expected to couple to photons through the Lagrangian interaction term
$\mathcal{L}_{a\gamma} = -\frac{1}{4}\coupling a F_{\mu\nu}\tilde{F}^{\mu\nu}$,\cite{Bernal:2023PhRvD.107j3046B,Porras-Bedmar:2024PhRvD.110j3501P}
where $F_{\mu\nu}$ is the electromagnetic field strength tensor and $\tilde{F}^{\mu\nu}$ its dual, $a$ is the ALP field, and \coupling is the effective ALP–photon coupling.
We consider ALPs of mass $\mass \geq 0.5$\,eV, which could decay into two photons with wavelength contributing to the COB or CIB.
Assuming that ALPs make up the entire dark matter content of the Universe, we compare the sum of the IGL measurements and ALP-induced component to the EBL intensity derived from $\gamma$-ray observations.\cite{Greaux:2024ApJ...975L..18G}
We show in Fig.~\ref{fig:alp_constraints} the upper limits on the ALP effective coupling \coupling corresponding to ALP contributions allowed in the EBL in addition to the IGL.
This result represents a significant improvement over previous limits,\cite{Bernal:2023PhRvD.107j3046B,Porras-Bedmar:2024PhRvD.110j3501P} and is comparable with other recent works.\cite{Acharyya_Moriond}

\section{Measurements of the Hubble constant}
\label{sec:hubble}

The local Hubble constant, \hubble, quantifies the current expansion rate of the Universe.
It is the subject of the Hubble tension, between measurements derived from early-Universe observations of the CMB,\cite{PlanckCollaborationAghanim:2020A&A...641A...6P}
and those obtained from local distance-ladder methods.\cite{Riess:2022ApJ...934L...7R}
The value of \hubble can be independently constrained by the propagation of VHE $\gamma$-rays:
$\gamma$-ray cosmology measurements of the EBL depend on \hubble through Equation~\ref{eq:distance_element}, while the EBL derived from galaxy counts depends on the fraction of diffused components \fdiff but not on \hubble.
The value of \hubble can then be obtained using $\gamma$-rays below VHE by comparing the reconstructed optical depth of the EBL,\cite{Dominguez:2024MNRAS.527.4632D} which depends on the redshift-evolution of the IGL, or independently from this evolution by comparing the measured local EBL intensity obtained from VHE $\gamma$-rays.\cite{Greaux:2024ApJ...975L..18G}

\begin{figure}[t!]
    \centering
    \includegraphics[width=0.72727\linewidth]{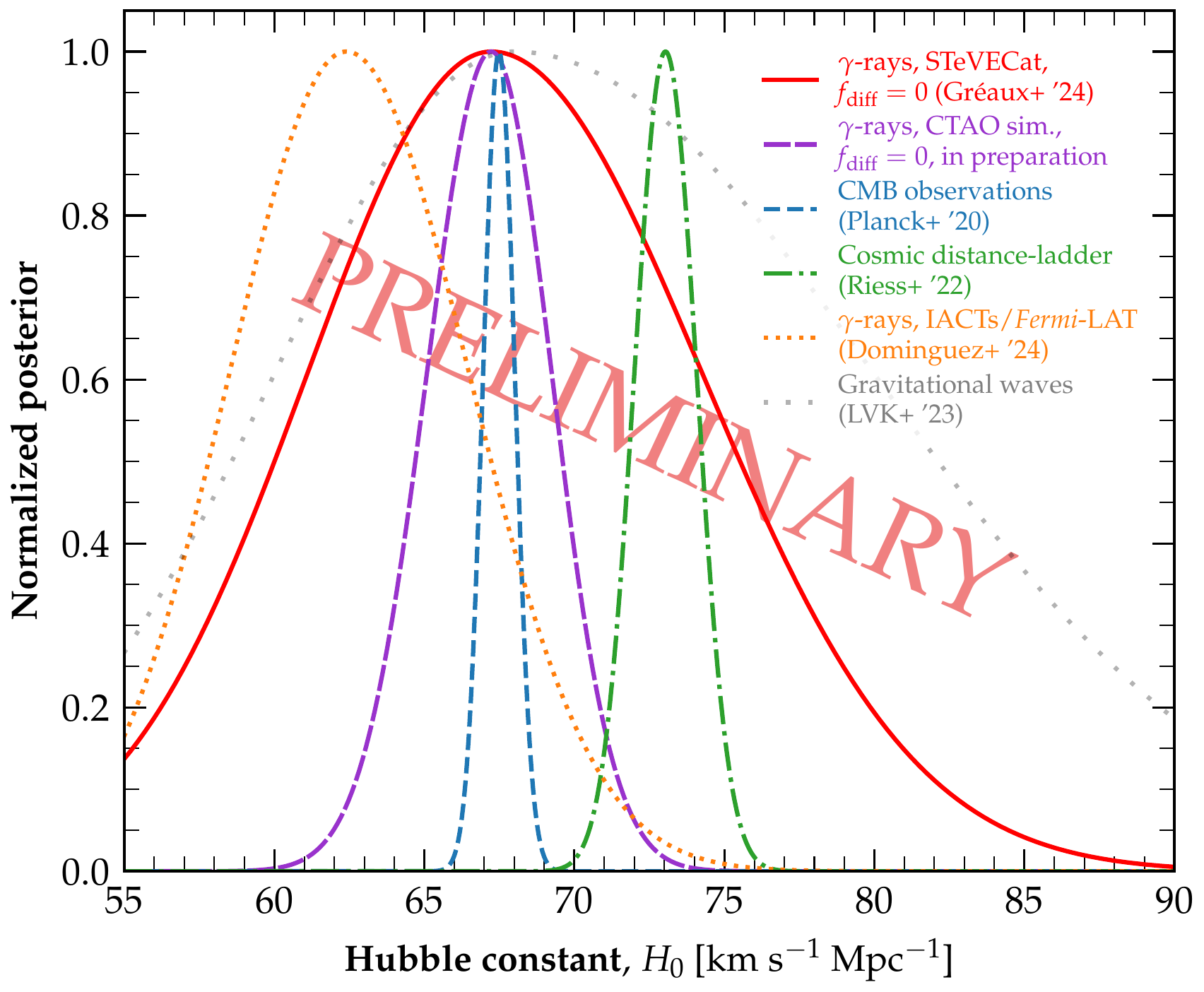}
    \caption[]{
       Normalized posterior distribution for \hubble. The measurements obtained from CMB observations,\cite{PlanckCollaborationAghanim:2020A&A...641A...6P}
       from the cosmic distance-ladder,\cite{Riess:2022ApJ...934L...7R}
       and from gravitational waves\cite{LVK:2023ApJ...949...76A}
       are shown in dashed blue, dashed-dotted green, and loosely dotted gray, respectively.
       $\gamma$-ray cosmology measurement using the EBL evolution\cite{Dominguez:2024MNRAS.527.4632D}
       and EBL intensity\cite{Greaux:2024ApJ...975L..18G} are shown in dotted orange and solid red, respectively.
       Precision prospects from CTAO simulations\cite{Greaux:20252h} are shown in dashed purple considering the value $\fdiff=0$.
       Adapted from \cite{Greaux:20252h}.
    }
    \label{fig:hubble}
\end{figure}

Thanks to upcoming large-scale surveys and instruments dedicated to low-surface brightness measurements, uncertainties on galaxy-count measurements of the EBL are expected to reach the percent level.\cite{Driver:2021arXiv210212089D}
The next generation of VHE $\gamma$-ray instruments, CTAO, is expected to significantly improve the precision of $\gamma$-ray observations, which will in turn improve the precision on the $\gamma$-ray cosmology measurement of the EBL intensity.\cite{CTAO:2021JCAP...02..048A}
Simulations showed that a precision of $3\,\%$ on \hubble could be achieved by CTAO.\cite{Greaux:20252h}
We show in Fig.~\ref{fig:hubble} what this precision could represent, along with the measurements described in this Section.

\section{Conclusion}

The recent progress in VHE $\gamma$-ray astronomy has led to the precise measurement of the EBL,\cite{Greaux:2024ApJ...975L..18G} in agreement with the leading estimates from galaxy counts.\cite{Driver:2016ApJ...827..108D,Koushan:2021MNRAS.503.2033K} This concordance has allowed both new constraints on the decay rate of hypothetical ALPs and measurements of the Hubble constant \hubble independently from the Hubble tension. Future IGL measurements with percent-level accuracy,\cite{Driver:2021arXiv210212089D} when combined with future CTAO data, could enable a determination of \hubble with a precision at the $3\,\%$ level.\cite{Greaux:20252h} The combination of such a measurement at $z = 0$ with estimates derived from the redshift evolution of the EBL\cite{Dominguez:2024MNRAS.527.4632D} could provide a powerful, independent avenue to address the Hubble tension.

\section*{References}
\bibliography{moriond}

\end{document}